# Minimum-Energy Scheduling with Wake-Up Costs

## Online Equivalence and Offline Complexity

Gunther A. Bidlingmaier

**Abstract.** We consider deadline scheduling on identical fixed-speed processors that can be powered down while idle. Jobs may be preempted and migrated. Offline, deciding whether a given energy budget suffices is strongly NP-complete for every fixed positive rational wake-up cost, even when each job is either confined to a single slot or available throughout the horizon. This holds both when the processor limit is part of the input and when processors are unlimited. For two processors and unit wake-up cost, the restriction to exactly two jobs with a choice of execution slots is weakly NP-complete. With at most one flexible job and unit wake-up cost, we give a polynomial-time exact algorithm for any processor limit. Online, with an unlimited supply of processors, a $\rho(m)$-competitive algorithm for machine minimization gives a $(9\rho(m) + 4)$-competitive energy algorithm, where $m$ is the offline minimum processor count. A converse reduction holds even for an unknown horizon. Thus a deterministic constant competitive ratio exists for one problem exactly when it exists for the other. The forward reduction gives an $O(1 + \log \log(2 + m))$ energy ratio for arbitrary job sizes and releases, uniformly over wake-up costs and job counts.

## 1 Introduction

A processor can save energy by switching off as soon as its last job finishes. If another job arrives soon afterwards, a fresh start may cost more than the idle time saved. With several processors, the scheduler also chooses how much work to execute in parallel. Finishing two jobs side by side may require an extra wake-up even when a single processor could meet both deadlines. On the other hand, using only the minimum feasible number of processors can spread their powered time over a long part of the horizon.

Irani, Shukla and Gupta [1] introduced the single-processor scheduling problem with a wake-up cost. Irani and Pruhs [2] distinguished the choice of when to power a processor down from that of how fast to run it. We study the first choice on parallel processors running at a fixed speed. A job may resume on a different processor after a preemption, but it can use only one processor at a time. Two questions arise from the same deadline constraints. How many processors suffice? How much energy suffices when processors can switch off? With all jobs known, a flow computation answers the first question. The second is NP-hard even for two processors and strongly NP-hard when the processor supply is unrestricted. With jobs revealed at release, however, an online algorithm for either objective yields a competitive guarantee for the other.

**Offline power-down scheduling.** On one processor, the Left-to-Right algorithm of Irani, Shukla and Gupta [1] gives a 2-approximation. Baptiste [3] found a polynomial-time dynamic program for unit jobs. Baptiste, Chrobak and Dürr presented an exact $O(n^5)$ algorithm for arbitrary processing times at ESA 2007. Their full paper [4] asked whether one could solve the parallel-processor problem as well. Demaine, Ghodsi, Hajiaghayi, Sayedi-Roshkhar and Zadimoghaddam [5] gave an $O(n^7 m^5)$ algorithm for minimizing gaps for unit jobs on $m$ processors. When release times and deadlines have the same ordering, Angel, Bampis and Chau [6] gave a faster exact algorithm for unit jobs on parallel processors with unit wake-up cost. Long jobs introduce a difficulty absent from the unit-job case. Even if several processors are idle in a slot, only one of them can contribute to the remaining work of a particular job.

For arbitrary processing times on parallel processors, Antoniadis, Garg, Kumar and Kumar [7] gave the first constant-factor approximation, with ratio $3 + \varepsilon$ in polynomial time. Antoniadis, Kumar and Kumar [8] improved the ratio to $2 + \varepsilon$. The greedy PLTR algorithm [9] gives a schedule of energy at most $2 \text{ OPT} + P$, where $P$ is the total processing volume. Both [7] and [9] explicitly left NP-hardness open. We answer this question in two regimes. At unit wake-up cost, Theorem 8 gives NP-hardness on two processors with just two jobs whose execution slots can be chosen. With just one such job the optimum can be found in polynomial time, even with arbitrarily many processors (Theorem 9). Theorem 10 shows that the difficulty persists for polynomially bounded times if we allow more processors and more flexible jobs. All flexible jobs can have the same window, and all other jobs can have unit length and zero slack.

**Online power-down scheduling.** Chen, Kao, Lee, Rutter and Wagner [10] studied a preemptive, nonmigratory model with an unlimited supply of processors. They obtained a constant competitive ratio for unit jobs with unrestricted arrivals. Their algorithm already uses online machine minimization to decide how many processors to wake. For arbitrary job sizes, they gave a 4-competitive algorithm using two processors when the input is feasible on one. They also treated inputs partitioned into known, individually feasible streams, comparing energy with a schedule dedicating a processor to each stream. Liang, Iwama and Liao [11] improved the dual-machine bound to 3 under the one-processor feasibility promise.

Here job lengths and processor demand are both unrestricted, and the comparison schedule may migrate jobs freely. A simple baseline runs each of the $n$ jobs immediately on a fresh processor. For $n$ unit jobs released together with common deadline $n$, this policy spends $n(1 + q)$. One processor running all jobs consecutively spends just $n + q$. The ratio approaches $n$ as the wake-up cost $q$ grows. Our ratio depends only on the minimum feasible processor count $m$ and is $O(1 + \log \log(2 + m))$. We know of no earlier bound of this order for arbitrary processing times against the unrestricted migratory energy optimum. Even on unit jobs, machine minimization has a sharp benchmark. Devanur, Makarychev, Panigrahi and Yaroslavtsev [12] proved that the optimal deterministic ratio is $e$. The reduction can use any competitive online machine scheduler. Chen, Megow and Schewior [13] obtained a logarithmic machine bound, and Im, Moseley, Pruhs and Stein [14] improved it to doubly logarithmic. Theorem 6 implements the latter bound in integer slots. The converse explains why a constant for energy on general inputs would also settle constant competitiveness for online machine minimization.

**Power states and processor speed.** When the work schedule fixes the idle intervals, the power manager must decide how deeply to sleep before the next request arrives. Augustine, Irani and Swamy [15] analyzed this decision for devices with several sleep states. Antoniadis, Coester, Eliáš, Polak and Simon [16] used predictions of idle-period lengths to improve energy consumption when the predictions are accurate while retaining a worst-case guarantee. In our problem, the scheduler itself determines the idle intervals by choosing when to process each job.

A processor with variable speed can spend extra energy to finish a job sooner and create a longer sleep interval. For a single processor with deadlines and a sleep state, Albers and Antoniadis [17] established NP-hardness and a $\frac{4}{3}$-approximation. Antoniadis, Huang and Ott [18] subsequently gave a fully polynomial-time approximation scheme. More recently, Antoniadis, Graafsma, Hoeksma and Vlasiou [19] proved hardness for minimizing total flow time plus energy on one variable-speed processor, even with unit job weights. In both our hardness constructions all processors run at the same fixed speed and all deadlines must be met. The choice is which jobs to run side by side to avoid additional wake-ups.

**Contributions.** The forward reduction uses blocks of roughly the length of one wake-up cost. A short job with a complete block available can share the setup cost with other jobs. A short job without one must be handled locally, where a bound on simultaneous processing translates into a bound on energy. The converse follows by making the first wake-up expensive compared with the whole horizon.

Offline, we force all processors to be busy at a sequence of separators. Keeping the last processor busy between two separators saves a wake-up. The first reduction encodes an exact-cardinality Subset Sum instance in the lengths of the intervening blocks. The second uses just seven slots per block. Each block represents a triple in an exact cover instance. An energy bound determines how many jobs run in each slot. To determine which jobs run, we pair each element with a reflected label so that every block has the same label sum. The work requirements then force equality in a weighted counting bound, even though jobs can migrate and resume in any eligible slot.

## 2 Model and feasibility

The finite job set is $J$. Job $j$ has integer release $r_j \geq 0$, exclusive deadline $d_j$, window $W_j = [r_j, d_j)$ of integer slots, and requirement $p_j \in \{1, ..., |W_j|\}$. In the inclusive convention of PLTR its last eligible slot is $d_j - 1$. In each slot a job may run on at most one unit-speed processor. A job may pause and resume on any processor. Write $P = \sum_j p_j$. An offline instance has a specified processor limit when indicated. Online there are arbitrarily many processors. The scheduler learns the entire current arrival batch before selecting jobs to run and processors to power in that slot. Future decisions may be revised. We consider deterministic policies with a purely multiplicative guarantee on every finite input.

Processors start off. Waking a processor costs $q \geq 0$, powering it for a slot costs one, and switching off is free. If a schedule has $U$ maximal powered runs of combined length $R$, its energy is $R + qU$. In particular $P \leq R$. We write $\mathrm{OPT}$ for minimum feasible energy and $m^*$ for the smallest feasible processor count. Different schedules may attain these two minima.

**Observation 1 (forced volume).** *An instance fits on $m$ processors precisely when every set $Q$ of slots satisfies $\sum_j \max(0, |Q \cap W_j| - \ell_j) \leq m\ |Q|$, where $\ell_j = |W_j| - p_j$ is the slack of job $j$.*

In the feasibility network, the source sends at most $p_j$ units to job $j$, each eligible job–slot edge has capacity one, and each slot sends at most $m$ units to the sink. For fixed source-side slots $Q$, minimizing the cut over the placement of the jobs gives capacity $m|Q| + \sum_j \min(p_j, |W_j \setminus Q|)$. Comparing this with $P$ proves the assertion by integral max flow. For binary-encoded times, we can coalesce slots between successive releases and deadlines. A segment of length $D$ accepts $mD$ units and at most $D$ per eligible job. To expand its flow, write the assigned job volumes consecutively along rows of $D$ slots. A job split between two rows uses disjoint time coordinates because its volume is at most $D$. This also proves that the coalesced network computes the exact minimum peak by binary search over $m$.

## 3 From a machine bound to an energy bound

**Theorem 2.** *Let $\rho \geq 1$ be nondecreasing. Suppose a slotted online policy uses at most $\rho(m)m$ processors on every instance feasible on $m$. There is an online policy of energy at most $(9\rho(m^*) + 4)\mathrm{OPT}$. Its machine subproblems may be supplied a horizon bound. The energy policy requires no such bound.*

Fix a feasible comparison schedule of energy $R + qU$. If $q < 1$, execute every job immediately and contiguously on a fresh processor. This costs $P + q|J| \leq 2R$. Assume $q \geq 1$ and put $B = \lfloor q \rfloor$. Time is partitioned into blocks $I_i = [iB, (i + 1)B)$. Each arrival enters one of the following three pools.

**Long jobs.** If $p_j > B$, run the job immediately on its own processor and switch it off at completion. Since $p_j > q$, their energy is at most twice their combined processing volume $P_1$.

**Short jobs containing no whole block.** Group the jobs by release block $i$. All jobs of group $i$ have windows contained in $I_i \cup I_{i+1}$, since extending past this interval would include the whole of $I_{i+1}$. Run one copy of the machine policy for this group, using its local horizon of $2B$. Assign its busy jobs to processors of lowest index, wake each when first needed, and keep it powered until the end of the group horizon. Let $m_i$ denote the group's minimum peak. Its energy is at most $(q + 2B)\rho(m^*)m_i$.

**Lemma 3.** *The groups have $\sum_i m_i \leq \frac{R}{B} + 3U$.*

At the busiest slot of any restricted comparison schedule, every busy processor belongs to a distinct powered run meeting the group's two blocks. If a run of length $L$ touches blocks $a$ through $b$, it can thus contribute to groups $a - 1$ through $b$. It touches at most $\frac{L}{B} + 2$ blocks.

Summing over the powered runs proves the lemma. As $B \leq q < 2B$, the energy of these groups is at most $\rho(m^*)(4R + 9qU)$.

**Short jobs containing a whole block.** The eligible whole blocks of each such job form a consecutive interval of indices. At the start of block $i$, form a batch if a pending job has $i$ as its last eligible index. Take every pending job eligible for $i$. All such jobs have already been released. Each job enters a batch by its last eligible block. Pack a batch of volume $V$ along $\left\lceil \frac{V}{B} \right\rceil$ processor rows of length $B$ as in Observation 1. Each row has a single busy interval and needs only one wake-up. Thus the batches cost at most $\left(1 + \frac{q}{B}\right)P_3 + qN$, where $P_3$ is their combined volume and $N$ their number.

**Lemma 4.** *The number of batches satisfies* $N \leq \frac{R}{B} + 4U$.

Choose one job that triggers each batch. The eligible index intervals of the chosen jobs are disjoint. Indeed, the earlier trigger’s interval ends at its batch, and a later trigger eligible then would already have been served. Assign each trigger to any comparison run executing it. A slot of that job belongs to an eligible block or to a partial block adjacent to an eligible one. A run touching blocks $a$ through $b$ can therefore charge each of its assigned triggers to a distinct index in $[a - 1, b + 1]$. There are at most $\frac{L}{B} + 4$ such indices. Summing proves the claim.

The two lemmas account for **every** fresh group and batch, including those separated by long gaps. Since $2P_1 + 3P_3 \leq 3R$, summing the three pools gives

$$E_{\text{alg}} \leq (4\rho(m^*) + 5)R + (9\rho(m^*) + 4)qU \leq (9\rho(m^*) + 4)(R + qU).$$

Choosing an optimal energy comparison proves Theorem 2.

# 4 From energy to machine minimization

**Theorem 5.** *A uniform energy ratio $C$ gives a machine ratio $(1 + \varepsilon)C$ for every $\varepsilon > 0$ when the horizon is known. On an unknown horizon a constructive reduction gives ratio $3(1 + \varepsilon)C$. A compactness argument gives existence at ratio $C$.*

Let $H \geq 1$ bound all deadlines and run the energy policy at $q = \frac{H}{\varepsilon}$. An offline schedule using $m^*$ processors can leave all of them on throughout the horizon at cost $m^*(q + H)$. If the online schedule ever executes $k$ jobs simultaneously, it has paid at least $kq$ in starts alone. Hence $k \leq (1 + \varepsilon)Cm^*$. Dispatching the same jobs on the first $k$ processors yields the desired machine schedule.

**An explicit reduction without a horizon.** We first show how to split each job at one arbitrarily prescribed slot boundary in its window. Suppose the two pieces have lengths $a, b$ and the original slack is $s = a + b - p$. Set

$$l = \min\left(a, \max\left(\left\lfloor \frac{s}{2} \right\rfloor, s - b\right)\right), \quad r = s - l,$$

using ordinary integer subtraction inside the maximum. Give the pieces demands $a - l$ and $b - r$, omitting zero demands. This assigns exactly $p$ units in total. Each piece either has zero demand or has slack at least $\left\lfloor \frac{s}{2} \right\rfloor$. The cases $a = 0$ and $b = 0$ allow a job to remain whole.

**Lemma 5a (one split per window).** *If the original jobs fit on $m$ processors, all their pieces fit jointly on $3m$. Each job may have a different split point.*

Fix a set $Q$ of slots. In one job’s window let $x = |Q \cap W_j|$ and $h = \left\lfloor \frac{s}{2} \right\rfloor$. The pieces together force at most $\min(p, (x - h)_+)$ units on $Q$. Indeed, if either piece has positive forced work it discounts at least $h$ marked slots, and their total work is $p$. For integer $x > h$ we have $x - h \leq 2x - s$, including for odd $s$. Thus the combined force is at most $\left(\min(|W_j|, 2x) - s\right)_+$.

There is one enlargement $E$ of $Q$ of size at most $3|Q|$ meeting **every** interval $W$ in at least $\min(|W|, 2|Q \cap W|)$ slots. Scan the timeline with an empty queue, inserting two units in each marked slot before serving one unit whenever possible. Do the same backwards and let $E$ be the union of the busy slots in both scans. Each scan serves at most $2|Q|$ units and both serve every marked slot. In an interval containing a slot outside $E$, the forward queue is empty there. All units inserted to its left within the interval were therefore served within that left part. The

backward scan gives the corresponding bound on the right. Intervals wholly in $E$ already satisfy the claim. Consequently every pair of pieces forces at most its original job's force on $E$. Sum over jobs and apply Observation 1 twice to prove the lemma.

Start with an epoch $[0, 1)$. At its opening its end $b$ is known. A job arriving during the epoch with deadline after $b$ is split at $b$ according to Lemma 5a. The first piece stays in this epoch. At $b$, open the next epoch ending at the larger of $b + 1$ and the maximum deadline of all jobs carried from the previous epoch (use $b + 1$ when there are none). All carried pieces now have deadlines within the new epoch. No job is split a second time. Jobs released exactly at $b$ are handled as new arrivals after the new endpoint is set.

Run a fresh known-horizon machine policy in each epoch, shifting time to its opening. Each new job reveals its current piece in time for the policy to act, and each carried piece is available at the opening. The joint comparison of Lemma 5a restricts to each epoch, so its optimum is at most $3m^*$. Distinct epochs reuse the same physical processors. The known-horizon construction gives peak at most $3(1 + \varepsilon)Cm^*$ throughout, with exact original service. This conversion is effective whenever the supplied energy policy is effective.

The factor three in this window transformation is attained on five slots. Release a unit job with window $[0, 3)$ at zero. At time one, release a rigid job with window $[1, 3)$ and two unit jobs with window $[1, 5)$. One processor suffices offline, executing the first unit at zero, the rigid job in the next two slots, then the last two units. In the transformation the first boundary is one and the next is three. The first unit is assigned to $[1, 3)$ by the split with lengths one and two. The later units are also assigned there, each by the split with lengths two and two. Including the rigid job gives five units in two slots, requiring three processors. This establishes tightness for the prescribed quota rule.

For the sharper existence statement, take the policy for horizon $h$ with $q = h^2$ for each positive integer $h$. Label jobs canonically within each batch. The finite input prefixes are countable, and on each prefix only finitely many sets of jobs can be selected in the current slot. Extend the policies arbitrarily outside their valid prefixes. Successively extract infinite subsequences agreeing on the action at the first prefix, then at the second, and so on. The diagonal sequence stabilizes on every fixed prefix and defines a causal policy. On a given finite input all its actions eventually agree with the actions of policies for arbitrarily large $h$. All deadlines are met and its peak is bounded by $C\left(1 + \frac{1}{h}\right)m^*$ along that sequence. Passing to the limit proves the claim. Compactness gives existence here. The epoch construction gives the explicit unknown-horizon alternative.

In particular, deterministic constant competitiveness for energy and for machine minimization are equivalent. The energy implication requires arbitrary wake-up prices, since the price encodes the horizon. For a fixed price, immediate execution already gives energy at most $(1 + q)P$.

# 5 A doubly logarithmic online algorithm

**Theorem 6.** *One slotted online policy has energy at most $O(1 + \log\log(2 + k))\mathrm{OPT}$, where $k = \min(m^*, \lfloor q \rfloor, p_{\max})$ and $p_{\max}$ denotes the largest job size on a nonempty instance.*

The machine algorithm of Im, Moseley, Pruhs and Stein [14] partitions jobs by relative slack. We describe the integral variant because rounding a fractional execution of a single job independently on different processors could assign it twice in one slot. Fix a positive upper estimate $m$ for the offline peak. Write $w_j = |W_j|$, $\lambda_j = \frac{\ell_j}{w_j}$, and $M = 12m$.

Jobs with $\lambda_j \geq \frac{1}{8}$ use earliest-deadline-first on $64m$ processors. For $\frac{1}{M} < \lambda_j < \frac{1}{8}$, assign jobs to bands with endpoints $\frac{1}{L}$ and $\frac{1}{L^2}$, where $L = 8, 8^2, 8^4, \ldots$. Use a fixed boundary tie rule. Each band gets $41m$ processors and runs preemptive shortest-original-job-first. These are the loose and intermediate band arguments of [14] with conservative constants. Both priorities change their selections only at arrivals or completions, hence at integer times. The remaining jobs have $\lambda_j \leq \frac{1}{M}$. Their treatment uses the following flow consequence.

**Lemma 7 (reducing slack).** *Suppose each job uses at least half its window and the instance fits on $m$ processors. Reducing every slack $\ell_j$ to any integer $\ell'_j \in \left[\frac{\ell_j}{2}, \ell_j\right]$ leaves the inflated instance feasible on $12m$ processors.*

Mark any set $Q$ of slots. Let $Q^+$ be the union of all intervals in the horizon in which at least half the slots are marked. Select qualifying intervals in descending length, discarding those intersecting an interval already selected. The selected intervals are disjoint, of total length at most $2|Q|$. Extending each by its own length on each side covers all discarded intervals, so $|Q^+| \leq 6|Q|$.

For any job window $W$, take the union of qualifying intervals contained in $W$. Every mark in $W$ belongs to this union. If it is a proper subset, each connected component has a neighbor outside it in $W$. A component with strictly more than half of its slots marked could adjoin that neighbor and still qualify. Thus $|Q^+ \cap W| \geq \min(2|Q \cap W|, |W|)$. Put $a = |Q \cap W_j|$. If $2a \leq w_j$ and $a > \ell'_j$, then $a - \ell'_j \leq 2a - \ell_j$ since $\ell_j - \ell'_j \leq \ell'_j < a$. If $2a > w_j$, the whole window belongs to $Q^+$ and inflated demand is at most $w_j \leq 2p_j$. In both cases the inflated forced volume on $Q$ is at most twice the original forced volume on $Q^+$. Observation 1 gives the bound $2m|Q^+| \leq 12m|Q|$.

**Very tight jobs.** Set $K = 128M$. Run jobs with $\ell_j < K$ immediately. Zero-slack jobs in a slot number at most $m$. For a positive-slack job covering $t$, tightness implies $w_j \geq M$. If $w_j \geq 4K$, its window contains at least $2K$ slots in $[t - 2K, t + 2K + 1)$, forcing at least $K$ processing there. Hence at most $5m$ such windows cover $t$. Shorter windows covering $t$ lie in $[t - 4K, t + 4K + 1)$ and each needs at least $\frac{M}{2}$ units. Their number is at most $2\frac{m(8K+1)}{M}$. All three groups together use $O(m)$ processors.

For $\ell_j \geq K$, replace the slack by $K\left\lfloor\frac{\ell_j}{K}\right\rfloor$, retaining at least half. Lemma 7 gives an $M$-processor comparator. Use the very-tight-job routine of Chen, Megow and Schewior [13] as analyzed in [14]. Each virtual job has $K$ equal delay budgets. In each slot scan unfinished jobs from newest release to oldest, breaking ties by a fixed key. A job inspected after $i$ dispatches uses budget $i$. It spends one unit waiting if that budget is positive, and executes otherwise, incrementing the dispatch count. Budget indices start at zero. Execution at index $K - 1$ would be a failure. The critical-pair bound for very tight jobs excludes this event. In the integral verification a failure yields a nonempty slot set $T$ covered at each slot by at least $128M$ critical windows, each with slack at most $128M|T \cap W_j|$. Lemma A.1 in the appendix shows that these two conditions are incompatible with feasibility on $M$ processors. Thus at most $K - 1$ virtual jobs execute in a slot. All budgets and demands are integral. Continue simulating an inflated job until its virtual completion, supplying real processing only up to the original requirement. For the extraction of the critical pair from a failed dispatch, we use the CMS history argument [14]. Its application to the integer dispatcher is also checked in the formalization.

**Unknown peak.** At release, compute the minimum peak of all jobs seen so far by Observation 1. Assign the new jobs to a permanent pool indexed by the smallest power of two at least that peak. Previously assigned jobs finish in their own pools. Each pool’s jobs are feasible on its estimate by restriction to the last prefix assigned to it, and all used estimates sum to less than $4m^*$. Only nonempty middle bands need processors. A job with positive integer slack has $\lambda_j \geq \frac{1}{1+p_j}$, while each middle-band job has $\lambda_j > \frac{1}{M}$. Squaring the band denominator at each step bounds their number by $O(1 + \log\log(2 + \min(m, p_{\max})))$.

In Theorem 2 only short jobs call the machine scheduler. Every local call has optimum at most $m^*$ and maximum size at most $\min(\lfloor q \rfloor, p_{\max})$. The proof of Lemma 3 therefore uses the common rate for $k$. This proves Theorem 6. With binary logarithms, an explicit upper coefficient verified for the energy ratio is $9 \cdot 4(64 + 3600 + 41(b + 4)) + 4$, where $b = \lfloor \log_2 \lfloor \log_2(2 + k) \rfloor \rfloor$. An empty input uses zero energy.

# 6 Offline complexity

A job is *rigid* if $p_j = |W_j|$, so it must run in every eligible slot. Every other job is *flexible*. The decision problem asks whether there is a feasible schedule of energy at most a given budget. Times and volumes are integers in binary. The price and energy budget may be binary-encoded rationals.

**Theorem 8.** *The offline energy decision problem is NP-complete. Hardness holds on feasible inputs with two processors, $q = 1$, and only two flexible jobs. The flexible jobs have identical windows and all distinct windows are laminar. On this subclass the problem is weakly NP-complete.*

**Construction.** In exact-cardinality Subset Sum, positive integers $a_1, ..., a_n$, a target $T$, and a cardinality $k$ are given. This problem is NP-hard by ordinary Subset Sum [20]. From $N$ weights $v_j$ and target $V$, form the weights $v_j + 1$ and $N$ additional copies of one. A choice of exactly $N$ weights sums to $V + N$ precisely when the original weights chosen sum to $V$. We may take $1 \leq k \leq n$, $0 \leq T \leq \sum_i a_i$, and $T \leq kb$ for $b = \max_i a_i$, since excluded cases can be decided directly.

Let $C = (k + 1)(b + 1)$. For item $i$, form a block of length $L_i$ with two phases of lengths

$$A_i = C - a_i, \quad B_i = 2a_i, \quad L_i = A_i + B_i = C + a_i.$$

Its first phase has no rigid work and its second has one rigid job occupying every slot. Place a one-slot separator before, between and after the blocks, each with two rigid unit jobs. Two further jobs $X, Y$ have the whole horizon as their common window and requirements

$$p_X = \sum_i A_i + 2T, \quad p_Y = kC - T.$$

Use budget $E_0 = P + 2 + n - k$. There are $3n + 4$ jobs. One job describes each long rigid phase, so the instance has polynomial bit length. Its distinct windows are disjoint or nested.

The deadlines are feasible for every constructed input. Each flexible requirement is positive and at most $\sum_i L_i$. Their total is at most $2nC = \sum_i (2A_i + B_i)$ using the bounds on $k$ and $T$. After the rigid work, the singleton and two-job capacity inequalities are precisely these three inequalities. To see sufficiency, use a flow from the two jobs to the residual slots, with unit job–slot edges. For a fixed subset of source-side jobs, a slot contributes the smaller of its residual capacity and the size of that subset to the minimum cut.

**Completeness.** Given a solution $S$ of size $k$, execute $X$ in all first phases and in the second phases of selected blocks. Execute $Y$ in the first phases of selected blocks. They receive exactly their demands. Together with the rigid work this keeps two processors busy in each selected block and one in each other block. Keep processor one on throughout and processor two on whenever required. Its starts after the initial separator number $n - k$, giving energy $E_0$.

| Block type | First phase | Second phase | At right separator |
|:---:|:---:|:---:|:---:|
| Selected | $X, Y$ | $X$, rigid | two rigid jobs |
| Unselected | $X$ | rigid | two rigid jobs |

Table 1: A schedule constructed from a subset. Starting the second processor at the right separator costs one after an unselected block.

**Soundness.** Write $b_i$ for the minimum number of busy processors in block $i$. Choose a slot attaining this minimum and let $h_i$ be the powered count there. The slot costs $h_i - b_i$ units in powered idle time. Between this slot and the right separator the powered count must reach at least two, costing at least $2 - h_i$ starts. Chosen slots, the corresponding ranges of transitions, and the two initial starts give disjoint charges. Hence

$$E \geq P + 2 + \sum_i (2 - b_i).$$

Let $S$ consist of the blocks with $b_i = 2$. Put $s = |S|$, and let $z$ count the blocks with $b_i = 0$. Since the sum is $n - s + z$, the budget implies $s \geq k + z$. During every first phase of a block in $S$, the only two available jobs are $X$ and $Y$, and both must run. In particular

$$\sum_{i \in S} A_i \leq p_Y = kC - T.$$

If $s \geq k + 1$, this would require $(k + 1)(C - b) \leq kC$, contrary to the choice of $C$. Thus $s = k$ and $z = 0$. The displayed inequality now gives $\sum_{i \in S} a_i \geq T$.

Every block needs at least one flexible job per first-phase slot. A selected block needs one additional flexible job in each first-phase slot and one in each second-phase slot. Consequently

$$p_X + p_Y \geq \sum_i A_i + \sum_{i \in S} L_i.$$

Substituting the two volumes and $s = k$ gives $\sum_{i \in S} a_i \leq T$. Equality recovers a solution to Subset Sum. This reasoning also allows extra processors. A block’s minimum busy count is still at most two because only two jobs can run in its first phase, and the idle and wake charges still cover $2 - b_i$.

**Example.** With items $1, 3, 4$, $k = 2$ and $T = 5$, the phase lengths are $(14, 2), (12, 6), (11, 8)$. Job $X$ needs 47 slots and $Y$ needs 25. Selecting the first and third blocks keeps the second processor busy across both of them. The 96 units of processing and three starts give the budget of 99. Changing $T$ to six leaves the blocks unchanged but moves the budget to 100. Every pair misses this target, so the new budget is unattainable.

## 6.1 Membership in NP

A schedule expanded slot by slot can be exponentially long in the input encoding. We give a polynomial certificate. For a powered count profile $h_t$, use processors $1, ..., h_t$ in slot $t$. From initial height zero this attains the least possible number of starts, $\sum_t \max(0, h_t - h_{t-1})$. All job assignments can follow this relabelling by migration. Clip heights to $|J|$. Clipping preserves sufficient capacity and cannot increase either total area or positive variation.

Split the horizon at every release and deadline, obtaining at most $2|J|$ segments of constant eligibility. Fix the two endpoint slots of each segment. For a nonconstant interior, inspect an occurrence of its minimum and one of its maximum. Permute the interior slots, carrying their assignments along, into increasing height order if the chosen minimum precedes the maximum, and decreasing order otherwise. Constant or empty interiors need no change. The positive variation of the original path of heights dominates that of the subsequence consisting of the endpoints and the two extrema in their original order. The sorted interior attains the latter variation, and the transitions across segment boundaries are unchanged. Total powered area is preserved. After sorting, there are at most $|J| + 3$ constant-height runs per segment.

The certificate records each run’s length, height and service volume for each job. Verify eligibility, total service, the energy computed from run heights, and the processor limit. In every run of length $D$ and height $h$, each job volume must be at most $D$ and the total at most $hD$. The row packing of Observation 1 realizes such a run. Thus the binary certificate is polynomial in the input length and the decision problem belongs to NP.

Finally, with two processors and two flexible jobs, dynamic programming over the expanded horizon $H$ stores the amounts completed of $X, Y$ and the previous powered count. At each slot try each feasible subset of unfinished eligible flexible jobs given the rigid load. Try each height covering the resulting load, charging that height plus any positive height increase for $q = 1$. The number of transitions is $O(H(p_X + 1)(p_Y + 1))$ once rigid loads are tabulated. This proves the pseudopolynomial upper bound in Theorem 8.

# 7 The case of one flexible job

**Theorem 9.** *With at most one flexible job, arbitrary processor limit $m$, and $0 < q \leq 1$, the offline optimum is computable in polynomial time on binary-encoded inputs.*

For any assignment of jobs to slots, label the busy processors by rank. On each processor, shutting down for an interior idle gap costs at most one wake-up, while staying powered costs at least one unit of idle time. Initial and final idle time can be removed. Formally, first rank the powered processors by height and place busy jobs on the lowest ranks, which can only reduce starts. On each rank, remove all remaining powered idle slots. Disconnecting successive busy runs costs at most the energy saved in the intervening gap. Hence some optimal schedule powers exactly its busy ranks. Its energy is $P$ plus $q$ times the positive variation of the busy count from zero.

Let $f_t$ be the rigid load, with zero height outside the horizon. If any $f_t > m$, report infeasibility. Within the flexible job's window the selectable slots satisfy $f_t < m$. Partition them into maximal constant-load runs using the rigid endpoints and the flexible window endpoints. In one such run of length $D$ and height $f$, put $\alpha = 1$ if the preceding rigid height is at most $f$, and zero otherwise. Put $\beta = 1$ if the following rigid height is strictly greater than $f$, and zero otherwise. Let $y_1, ..., y_D$ indicate selection within the run. Its contribution to the change in the number of starts is

$$\alpha y_1 - \beta y_D + |\{i : 1 \leq i < D, y_i = 0, y_{i+1} = 1\}|.$$

Indeed, on a strict rigid rise the change in positive variation is the new selection bit minus the old bit. A strict fall contributes zero. Equal-height boundaries can occur at the endpoints of the flexible window, where the outside bit is zero. This accounts separately for the two contributions at a boundary shared by two runs.

For selected volumes zero, strictly between zero and $D$, and equal to $D$, the minimum changes are respectively $0$, $\min(\alpha, 1 - \beta)$ and $\alpha - \beta$. In the intermediate case a prefix or suffix attains the minimum. Selecting both endpoints with a gap incurs at least one internal rise, and selecting neither endpoint with positive volume also incurs an internal rise. Thus a run of type $(0, 1)$ saves one start exactly when filled. A run of type $(1, 0)$ costs one whenever used. The remaining types can supply any volume at zero change.

Let $p$ be the flexible demand and $D_0$ the total capacity outside the costly runs. Take as many of the shortest saving runs as fit into $p$, say $s$. Take the fewest of the longest costly runs that cover $\max(0, p - D_0)$ slots, say $c$. If total eligible capacity is below $p$, the instance is infeasible. Every choice incurs at least $c - s$ additional starts. For $p \leq D_0$, fill the $s$ saving runs and distribute the remainder in other noncostly capacity. For $p > D_0$, fill all noncostly capacity and place the remainder in the $c$ chosen costly runs. Both attain the bound. The optimum is therefore $P + q(U_0 + c - s)$, where $U_0$ is the number of rigid starts under rank assignment. The sweep and sorts take $O(|J| \log(2 + |J|))$ operations on binary integers. Together with Theorem 8 this identifies a sharp change in exact complexity between one and two flexible jobs at $q = 1$.

## 8 Strong NP-completeness

The pseudopolynomial algorithm in Section 6 exploits the fact that only two jobs have any flexibility. We now allow the number of such jobs to grow, while keeping their windows identical.

**Theorem 10.** *For $q = 1$, the offline energy decision problem is strongly NP-complete, both when the processor limit is part of the input and when the supply is unlimited. Hardness holds on feasible inputs in which every job window is a singleton or the entire horizon.*

**Construction.** Take an instance of Exact Cover by 3-Sets with universe $U = \{1, ..., u\}$, $u = 3k > 0$, and $N$ triples $T_i$. We ask whether $k$ of the triples cover every element exactly once. We assume each element occurs at least once. The problem is NP-complete even when each occurs exactly three times [21, Theorem A.1]. Let $M = 2u + 1$ be the processor count. Place $N$ blocks of seven slots between $N + 1$ separating slots, so $H = 8N + 1$. The set of labels for block $i$ is

$$B_i = \{0\} \cup T_i \cup \{M - a : a \in T_i\}.$$

The labels are distinct and sum to $3M$. Use them in increasing order. Fix $M$ unit jobs to each separator and $M - 1 - r$ unit jobs to each slot labelled $r$.

Create $M$ flexible jobs $J_0, ..., J_{M-1}$ with window $[0, H)$. In the baseline $J_j$ runs in the $a_j$ block slots with label $r > j$. Set

$$p_0 = a_0 + k, \quad p_j = a_j + 1 \quad (1 \leq j < M).$$

All deadlines are feasible. In each slot labelled $r$ the baseline leaves room for $J_r$. Use $k$ distinct zero slots for the extra work of $J_0$ and one occurrence of each positive label for the corresponding job. This works independently of whether there is an exact cover.

Every block slot in the baseline uses $M - 1$ processors. The extra volume is $k + 2u = 7k$. Thus the total volume $P$ and our chosen budget $E$ are

$$P = MH - 7(N - k), \quad E = P + M + N - k.$$

**Completeness.** Given an exact cover, select its $k$ blocks. Add $J_r$ to the baseline in every slot labelled $r$ of a selected block. Each positive label occurs once among the selected blocks, and zero occurs $k$ times. Thus the job volumes are exact. Keep $M - 1$ processors on throughout. The last processor is on in the separators and the selected blocks. There is no powered idle time, and the $M$ initial starts and $N - k$ restarts attain $E$.

**The energy budget forces a binary choice.** Consider any schedule costing at most $E$. First suppose there are $M$ processors. Each separator is full. For each block $i$, let $c_i$ count powered idle slots in the block plus the number of starts from just after its left separator through its right separator. Thus $\sum_i c_i \leq N - k$. If slot $(i, r)$ has $b = b_{ir}$ busy and $h$ powered processors, it contributes $h - b$ idle units and reaching the right separator requires at least $M - h$ starts. Therefore $M - b \leq c_i$ at every slot. Summing over the blocks gives

$$7(N - k) = MH - P = \sum_i \sum_{r \in B_i} (M - b_{ir}) \leq 7 \sum_i c_i \leq 7(N - k).$$

Equality holds in every slot. The zero slot has $M - 1$ rigid jobs, so $c_i \in \{0, 1\}$. Write $s_i = 1 - c_i$. Exactly $k$ blocks have $s_i = 1$, and the number of flexible jobs running in slot $(i, r)$ is exactly $r + s_i$.

**The work requirements force the identities.** Assign weight $j$ to job $J_j$. The baseline runs the $r$ smallest jobs by weight. Among all choices of $r + s_i$ distinct jobs the unique minimum-weight choice takes these $r$ jobs and, if $s_i = 1$, also $J_r$. Consequently the extra weight above the baseline is at least $rs_i$ in that slot. Summing yields

$$\sum_{j=0}^{M-1} j(p_j - a_j) \geq \sum_i s_i \sum_{r \in B_i} r = 3Mk.$$

But the left side equals $1 + \ldots + (M - 1) = uM = 3Mk$. Thus every slot attains its unique minimum. For a fixed choice of selected blocks this determines the set of jobs in every slot. In particular $J_a$ for $a \in U$ receives its one extra unit precisely in a selected block containing $a$. Each such block supplies one extra unit to $J_a$, so the selected triples cover each element exactly once.

**Size.** There are at most $MH + M$ jobs, $M = 6k + 1$, $H = 8N + 1$ and $E \leq M(H + 1)$. The transformation is polynomial even with unary data. Together with the certificate in Section 6.1, this proves strong NP-completeness for a specified limit.

**Unlimited processors.** A separator may now do extra work. Its deficit $M - b$ is nonpositive, so the sum of the deficits in the blocks is at least $7(N - k)$. The same upper bound still holds because every right separator needs at least $M$ processors. Equality forces all separator deficits to vanish. The rest of the proof applies unchanged. The certificate in Section 6.1 also applies since clipping the powered height at the number of jobs never increases energy. $\square$

**Corollary 11.** *Theorem 10 holds for every fixed positive rational wake-up cost $q$.*

Choose a constant integer $L \geq 1$ with $W = 7L > q$. Repeat each block slot $L$ times, using fresh rigid unit jobs in every copy. Leave the separators unchanged. Multiply all flexible job volumes by $L$. With the new total volume $P'$, the budget is $P' + q(M + N - k)$. An exact cover again attains it.

For the converse, let $I$ be all powered idle time and $S$ the number of starts after the initial separator. Summing the deficits in the blocks now gives

$$W(N - k) \leq I + WS, \quad I + qS \leq q(N - k).$$

Indeed each slot’s deficit is bounded by its own powered idle count plus the starts still required through its right separator. Each start is counted at most $W$ times. Since $W > q$, subtraction gives $S \geq N - k$, hence $S = N - k$ and $I = 0$. Equality forces every separator to have exactly $M$ busy processors and each block to have constant deficit equal to its number of starts. The zero label again makes that deficit binary. The weight argument scales by $L$ on both sides, so the selected triples form an exact cover. For rational $q$ we may clear the fixed denominator in the budget comparison. The increase in the size of the instance is polynomial.

## 8.1 The order of the rigid loads

Return to $q = 1$. When every element occurs exactly three times, counting incidences gives $N = u$. Apart from the zero label, which occurs $N$ times, each label occurs exactly three times. Hence

$$p_0 = 6N + k, \quad p_j = 3(M - 1 - j) + 1 \quad (1 \leq j < M).$$

For a given $u$, the entire list of flexible job volumes, the multiset of rigid slot loads, the horizon, processor count and budget are fixed. The triple system is encoded solely in the order of the rigid loads.

**Example.** Take $u = N = 6$, $k = 2$, $M = 13$. Write 124 for $\{1, 2, 4\}$. Its seven labels are $0, 1, 2, 4, 9, 11, 12$, adding up to 39. The rigid and flexible counts are as follows.

| Label $r$ | 0 | 1 | 2 | 4 | 9 | 11 | 12 |
| --- | --- | --- | --- | --- | --- | --- | --- |
| Rigid load | 12 | 11 | 10 | 8 | 3 | 1 | 0 |
| Flexible if unselected | 0 | 1 | 2 | 4 | 9 | 11 | 12 |
| Flexible if selected | 1 | 2 | 3 | 5 | 10 | 12 | 13 |

In the following two instances $H = 49$, $P = 609$ and $E = 626$. The first two triples in the first row form an exact cover. No triple in the second row has its complement in the row.

| Triples | Exact cover | Minimum energy |
| --- | --- | --- |
| 123, 456, 124, 356, 135, 246 | Yes | 626 |
| 124, 235, 346, 451, 562, 613 | No | 627 |

For the second row, begin with the baseline. To attain energy 627, add all seven extra jobs in block 124. In block 346 add only $J_0, J_3, J_{10}$ at their respective labels. The four remaining slots of that block are consecutive. In the first slot of each of the four other blocks, add one of $J_5, J_8, J_6, J_7$, using each once. The last processor has one gap in each block except 124, for a total of five restarts. The absence of an exact cover rules out 626.

# 9 Verification and open questions

The accompanying Lean development verifies the two online transfers and Theorem 6, including service, online compatibility and the parameter-dependent inequality against every feasible energy comparison. For the constructive unknown-horizon variant, Lean additionally checks the cut inequality in Lemma 5a. The epoch argument is given in Section 4.

For Theorem 8 the offline formalization verifies the energy inequality for busy and powered traces and the volume implications in the subset construction. For Theorem 10, `PLTR.OfflineExactCover.reduction` verifies both directions of the reduction for the specified limit $M$ and $q = 1$. The formal schedule records which flexible jobs run and how many processors are off in each block slot. As in Section 6.1, powering the lowest ranks first realizes the minimum number of starts for the recorded heights. The translation to processor assignments, the size bounds, NP membership, Theorem 9, the unlimited-supply extension and Corollary 11 are proved in this paper.

Independent computations checked the subset construction on 1,793 instances and the one-job formula in 21,430 comparisons. For the exact cover reduction we solved the original slot constraints by mixed-integer programming on 60 instances. At both $M$ and $2M$ processors the energy decision agreed with exhaustive enumeration of exact covers. The second limit suffices for unlimited supply since at most $2M$ jobs can execute in any slot. Generative AI tools were used to develop the proofs, carry out the computational checks and draft the manuscript. The source and verification commands are available in the public repository.

Theorem 10 uses a growing number of processors. Does strong NP-hardness already hold for two processors with an arbitrary number of flexible jobs? The complexity also remains open when all processing requirements belong to $\{1, 2\}$. Online, a uniform constant for machine minimization would immediately give a uniform energy bound by Theorem 2. A superconstant lower bound for deterministic unrestricted machine minimization would rule out such an energy bound by Theorem 5. The doubly logarithmic upper bound leaves both possibilities open.

# Appendix. The interval-cover bound

**Lemma A.1.** *Suppose jobs fit on $M \geq 12$ processors and have relative slack at most $\frac{1}{M}$. Put $K = 128M$. No subfamily $G$ and nonempty set $T$ of slots satisfy both of the following properties. Every slot in $T$ lies in at least $K$ windows of $G$, and each $j \in G$ has $\ell_j \leq K|T \cap W_j|$.*

For any finite family of intervals there is a subfamily with the same union that covers each slot at most twice. Indeed, take an inclusion-minimal cover. Among three intervals sharing a slot, one with the leftmost endpoint and one with the rightmost endpoint together cover the third (if both extrema occur in one interval, it alone suffices). Minimality excludes triple coverage.

Starting with $G$, remove such a cover, then cover the union of the remaining windows and remove that cover. Do this $2M$ times. Let $X$ be all removed jobs, $S$ the initial union and $Q$ the surviving union. Every slot of $Q$ belongs to at least $2M$ removed windows. Each slot belongs to at most $4M$ removed windows. The comparison can execute at most $M|Q|$ units there, so counting covered yet unexecuted slots of the removed jobs gives

$$M|Q| \leq \sum_{j \in X} \ell_j.$$

In the first round the right side is at most $K \sum_{j \in X} |W_j \cap T| \leq 4MK|T|$. Thus the union after this round has size at most $4K|T|$.

Repeat the round ten times on surviving jobs. In each round tightness gives $\sum_{j \in X} \ell_j \leq \left(\frac{1}{M}\right) \sum_{j \in X} |W_j| \leq 4|S|$, so $|Q| \leq \left(\frac{4}{M}\right)|S|$. Each of the eleven rounds removes at most $4M$ windows at any slot. Since $K > 44M$, all slots of $T$ remain in the final union. Consequently $|T| \leq \left(\frac{4}{M}\right)^{10} \cdot 4K \ |T|$. Cancelling the positive cardinality and substituting $K = 128M$ yields $M^9 \leq 512 \cdot 4^{10}$, already false at $M = 12$. This proves the lemma.

# Bibliography

[1] S. Irani, S. K. Shukla, and R. K. Gupta, “Algorithms for Power Savings,” in *Proceedings of the Fourteenth Annual ACM-SIAM Symposium on Discrete Algorithms (SODA)*, 2003, pp. 37–46. [Online]. Available: https://mesl.ucsd.edu/pubs/irani_soda03.pdf

[2] S. Irani and K. R. Pruhs, “Algorithmic Problems in Power Management,” *ACM SIGACT News*, vol. 36, no. 2, pp. 63–76, 2005, doi: 10.1145/1067309.1067324.

[3] P. Baptiste, “Scheduling Unit Tasks to Minimize the Number of Idle Periods: A Polynomial Time Algorithm for Offline Dynamic Power Management,” in *Proceedings of the Seventeenth Annual ACM-SIAM Symposium on Discrete Algorithms (SODA)*, 2006, pp. 364–367. doi: 10.1145/1109557.1109598.

[4] P. Baptiste, M. Chrobak, and C. Dürr, “Polynomial-Time Algorithms for Minimum Energy Scheduling,” *ACM Transactions on Algorithms*, vol. 8, no. 3, p. 26:1–26:29, 2012, doi: 10.1145/2229163.2229170.

[5] E. D. Demaine, M. Ghodsi, M. Hajiaghayi, A. S. Sayedi-Roshkhar, and M. Zadimoghaddam, “Scheduling to Minimize Gaps and Power Consumption,” in *Proceedings of the Nineteenth*

*Annual ACM Symposium on Parallelism in Algorithms and Architectures (SPAA)*, 2007, pp. 46–54. doi: 10.1145/1248377.1248385.

[6] É. Angel, E. Bampis, and V. Chau, “Low Complexity Scheduling Algorithms Minimizing the Energy for Tasks with Agreeable Deadlines,” *Discrete Applied Mathematics*, vol. 175, pp. 1–10, 2014, doi: 10.1016/j.dam.2014.05.023.

[7] A. Antoniadis, N. Garg, G. Kumar, and N. Kumar, “Parallel Machine Scheduling to Minimize Energy Consumption,” in *Proceedings of the Thirty-First Annual ACM-SIAM Symposium on Discrete Algorithms (SODA)*, 2020, pp. 2758–2769. doi: 10.1137/1.9781611975994.168.

[8] A. Antoniadis, G. Kumar, and N. Kumar, “Skeletons and Minimum Energy Scheduling,” in *32nd International Symposium on Algorithms and Computation (ISAAC)*, 2021, p. 51:1–51:16. doi: 10.4230/LIPIcs.ISAAC.2021.51.

[9] G. Bidlingmaier, “Greedy Minimum-Energy Scheduling,” *Theory of Computing Systems*, vol. 69, p. 27, 2025, doi: 10.1007/s00224-025-10226-x.

[10] J.-J. Chen, M.-J. Kao, D. T. Lee, I. Rutter, and D. Wagner, “Online dynamic power management with hard real-time guarantees,” *Theoretical Computer Science*, 2015, doi: 10.1016/j.tcs.2015.06.014.

[11] Y.-C. Liang, K. Iwama, and C.-S. Liao, “Improving the Bounds of the Online Dynamic Power Management Problem,” in *33rd International Symposium on Algorithms and Computation (ISAAC)*, 2022, p. 28:1–28:16. doi: 10.4230/LIPIcs.ISAAC.2022.28.

[12] N. Devanur, K. Makarychev, D. Panigrahi, and G. Yaroslavtsev, “Online Algorithms for Machine Minimization.” [Online]. Available: https://arxiv.org/abs/1403.0486

[13] L. Chen, N. Megow, and K. Schewior, “An O(log m)-Competitive Algorithm for Online Machine Minimization,” *SIAM Journal on Computing*, vol. 47, no. 6, 2018, doi: 10.1137/17M116032X.

[14] S. Im, B. Moseley, K. Pruhs, and C. Stein, “An O(log log m)-Competitive Algorithm for Online Machine Minimization,” in *IEEE Real-Time Systems Symposium (RTSS)*, 2017. doi: 10.1109/RTSS.2017.00039.

[15] J. Augustine, S. Irani, and C. Swamy, “Optimal Power-Down Strategies,” *SIAM Journal on Computing*, vol. 37, no. 5, pp. 1499–1516, 2008, doi: 10.1137/05063787X.

[16] A. Antoniadis, C. Coester, M. Eliáš, A. Polak, and B. Simon, “Learning-Augmented Dynamic Power Management with Multiple States via New Ski Rental Bounds,” in *Advances in Neural Information Processing Systems*, 2021, pp. 16714–16726. [Online]. Available: https://proceedings.neurips.cc/paper_files/paper/2021/hash/8b8388180314a337c9aa3c5aa8e2f37a-Abstract.html

[17] S. Albers and A. Antoniadis, “Race to Idle: New Algorithms for Speed Scaling with a Sleep State,” *ACM Transactions on Algorithms*, vol. 10, no. 2, p. 9:1–9:31, 2014, doi: 10.1145/2556953.

[18] A. Antoniadis, C.-C. Huang, and S. Ott, “A Fully Polynomial-Time Approximation Scheme for Speed Scaling with a Sleep State,” *Algorithmica*, vol. 81, no. 9, pp. 3725–3745, 2019, doi: 10.1007/s00453-019-00596-3.

[19] A. Antoniadis, D. Graafsma, R. Hoeksma, and M. Vlasiou, “Refining the Complexity Landscape of Speed Scaling: Hardness and Algorithms,” in *43rd International Symposium on Theoretical Aspects of Computer Science (STACS)*, 2026. doi: 10.4230/LIPIcs.STACS.2026.7.

[20] R. M. Karp, “Reducibility Among Combinatorial Problems,” in *Complexity of Computer Computations*, Plenum Press, 1972, pp. 85–103. doi: 10.1007/978-1-4684-2001-2_9.

[21] T. F. Gonzalez, “Clustering to minimize the maximum intercluster distance,” *Theoretical Computer Science*, vol. 38, pp. 293–306, 1985, doi: 10.1016/0304-3975(85)90224-5.